\documentclass{nseJournal}

\usepackage[T1]{fontenc}
\usepackage[utf8]{inputenc}
\usepackage{lmodern}
\usepackage{amsmath,amssymb,amsthm,bm,mathtools}
\usepackage{graphicx}
\usepackage{booktabs}
\usepackage{tabularx}
\usepackage{multirow}
\usepackage{float}
\usepackage{xcolor}
\usepackage[nameinlink]{cleveref}
\usepackage{tikz}

\newcommand{\del}{\partial}
\newcommand{\x}{\bm{x}}

\newcommand{\Om}{\bm{\Omega}}

\newcommand{\sigmat}{\sigma_{\mathrm{t}}}
\newcommand{\sigmaa}{\sigma_{\mathrm{a}}}
\newcommand{\sigmas}{\sigma_{\mathrm{s}}}
\newcommand{\dt}{\Delta t}

\newcommand{\mcint}[1]{\left\langle #1\right\rangle_{\mathrm{MC}}}

\newcommand{\Mlabel}{\mathsf{M}}
\newcommand{\Hlabel}{\mathsf{H}}
\newcommand{\Dlabel}{\mathsf{D}}

\definecolor{gmcNavy}{HTML}{0C2340}
\definecolor{gmcGold}{HTML}{AE9141}
\definecolor{softblue}{HTML}{E9EFF7}
\definecolor{softgold}{HTML}{F6F0DF}
\definecolor{softgray}{HTML}{F3F4F6}
\definecolor{accentblue}{HTML}{2F6DB5}
\definecolor{accentgreen}{HTML}{2E7D32}
\definecolor{accentred}{HTML}{B23A48}
\newcommand{\Psiu}{\Psi_{\rm{u}}}
\newcommand{\Psic}{\Psi_{\rm{c}}}

\title{Labeled-particle hybrid Monte Carlo--discrete ordinates transport with quasi-Monte Carlo sampling}
\addAuthor{\correspondingAuthor{Johannes Krotz}}{a}
\correspondingEmail{jkrotz@nd.edu}
\addAuthor{Ryan G. McClarren}{a}
\addAffiliation{a}{Department of Aerospace and Mechanical Engineering\\ University of Notre Dame, Notre Dame, IN}
\addKeyword{hybrid stochastic-deterministic method}
\addKeyword{Monte Carlo}
\addKeyword{quasi-Monte Carlo}
\addKeyword{discrete ordinates}
\addKeyword{particle transport}
\addKeyword{discontinuous Galerkin}
\addKeyword{collision-based splitting}

\begin{document}
\titlePage

\begin{abstract}
We present a hybrid Monte Carlo–discrete ordinates method for linear transport based on a labeled-particle decomposition. The method combines explicit-scattering Monte Carlo, hybridized Monte Carlo, and a deterministic $S_N$ clean-up solve. In explicit mode, scattering is sampled directly; in hybridized mode, particles stream without sampled scattering, and the removed scattering contribution is accumulated as a deterministic source. We focus on a scatter-history-based switching rule, in which particles transfer to hybridized mode after $N_s$ collisions, and also demonstrate several alternative handoff policies. Relabeling from the deterministic representation back to particle form reconstructs the particle population while preserving source accounting, which allows the work split to be reset from step to step and supports quasi-Monte Carlo sampling on fixed-dimensional source variables. Numerical results on steady and transient benchmarks show that finite-$N_s$ hybrids can improve the effectiveness of source-sampled quasi-Monte Carlo while providing a practical lever for redistributing work between the particle and deterministic stages. The resulting framework opens a broad policy design space for balancing accuracy, cost, and implementation priorities.

\end{abstract}

\section{Introduction}\label{sec:introduction}

Numerical methods for kinetic transport equations are commonly divided into deterministic and Monte Carlo approaches. Deterministic methods discretize phase space directly. For time-dependent neutron or radiation transport, this requires resolving physical space, direction of flight, energy, and time, and the resulting number of unknowns can become prohibitive in high-resolution calculations and realistic geometries \cite{lewis1984computational,azmy2010advances}. Monte Carlo (MC) methods instead sample particle histories. Particles are emitted by volumetric sources, initial conditions, or boundary data, stream through the computational domain, and interact with materials through absorption and scattering. This particle-based construction handles complicated geometries and continuous physical variables naturally, but standard MC estimates have a root-mean-square error proportional to $N_p^{-1/2}$, where $N_p$ is the number of particle histories \cite{spanier2008monte,dupree2002monte}.

Hybrid stochastic--deterministic methods seek to combine the complementary strengths of these two approaches. Response-expansion and regional-coupling methods use localized MC information to construct deterministic couplings between regions \cite{mosher2006incident,zhang2012comet}. Variance-reduction methods use deterministic adjoint or importance information to bias MC histories toward quantities of interest \cite{wagner1998automated,wagner2014fw}. High-order/low-order methods use particle calculations to close or correct lower-dimensional deterministic systems \cite{park2014moment,wollaber2016four}. A complementary class of hybrid methods decomposes the transport solution according to collision history, treating the low-scatter and high-scatter parts of a particle population differently \cite{hauck2013collision,crockatt2017arbitrary,crockatt2019hybrid,whewell2023multigroup,krotz_2024}.

 In the simplest version, particles are split into uncollided and collided particles. The first, uncollided leg of a history is treated by scatter-free MC ray tracing and the scattered contribution is passed to a deterministic solve. A broader family allows a particle to undergo a finite number $N_s$ of sampled material scatterings before the remaining high-scatter contribution is handed to the deterministic stage. Physically, increasing $N_s$ keeps more of the angularly structured, history-dependent part of transport in the particle calculation, while decreasing $N_s$ shifts more of the smoother multiple-scatter contribution into the deterministic clean-up solve. In that sense, $N_s$ is not only a modeling parameter but also a computational work-sharing lever: it determines how much of the transport is carried by explicit particle histories and how much is delegated to deterministic completion.

A fixed scatter limit is useful, but it is only one possible rule for dividing the particle and deterministic work. The more general mechanism is a labeled-particle source decomposition. Each particle is advanced in one of two computational modes. In the explicit-scattering MC mode, scattering events are sampled directly. In the hybridized mode, scattering is no longer sampled; instead, the particle follows a scatter-free, totally attenuated trajectory, and the scattering contribution removed from that trajectory is accumulated as a source for a deterministic solve. The handoff between these modes may be based on collision count, material region, cell location, optical thickness, time, particle weight, variance indicators, or computational load.

This interpretation separates the source accounting from the choice of switching policy. The essential requirement is that scattering be neither omitted nor counted twice. Scattering sampled during the explicit MC portion of a history must not also appear in the deterministic source. Conversely, whenever scattering is suppressed during a hybridized portion of a history, the corresponding expected scattered contribution must be supplied to the deterministic equation. This balance is the central principle of the labeled-particle formulation.

The second focus of this work is quasi-Monte Carlo (QMC) sampling. QMC methods replace independent pseudorandom points on the unit cube by deterministic or randomized low-discrepancy point sets. For sufficiently regular integrands, these point sets can converge faster than independent sampling \cite{halton1960,niederreiter1992,caflisch1998,lemieux2009}. Transport-related QMC studies include early neutron-transport experiments \cite{moskowitz1997}, quasi-random discrete-ordinates formulations \cite{konzen2019qrdom}, iterative neutron-transport solvers that avoid analog scattering \cite{pasmann2023qmc}, and radiative-transfer calculations with both deterministic and randomized low-discrepancy sampling \cite{kersch1994qmc,farmer2020qmc,palluotto2019rqmc}. Particle-transport histories are not ideal QMC integrands: the sampling map is discontinuous at material interfaces and domain boundaries, and in analog transport each source sample is followed by a history-dependent number of additional collision samples. In the present implementation, low-discrepancy sampling is applied only to the fixed-dimensional source-component, birth-location, birth-time, and initial-direction variables, while scattering distances and post-scatter directions remain pseudorandom. The hybrid structure partially limits the variability introduced by those additional pseudorandom draws. Under a finite-$N_s$ policy, each low-discrepancy birth sample is followed by at most $N_s$ explicitly sampled material scatterings before the history enters a scatter-free hybridized leg, and the inter-step remapping calculation is also scatter-free. The numerical results indicate empirically that this reduced collision variability can preserve the benefit of low-discrepancy source sampling more effectively than unrestricted scattering.

A shorter conference version of this work appeared in PHYSOR 2026 \cite{krotz_physor2026}. The present article is written as a self-contained expansion, with the full labeled-particle formulation, implementation details, and additional numerical studies.

The remainder of the paper is organized as follows. We first introduce the transport equation and the collision-order decomposition motivating the fixed-$N_s$ method. We then formulate the more general labeled-particle decomposition and identify the source-accounting condition that makes arbitrary switching policies consistent with the original transport equation. Next, we describe the MC, $S_N$--DG, remapping, and QMC components of the algorithm. Finally, we evaluate the resulting methods on one- and two-dimensional benchmark problems.

\section{Transport model and hybrid source accounting}
\label{sec:model_hybrid}

Let $X\subset\mathbb{R}^3$ be a spatial domain with Lipschitz boundary, and let $\mathbb{S}^2$ denote the unit sphere in $\mathbb{R}^3$. The angular flux
$\Psi=\Psi(\x,\Om,t)$ depends on position $\x=(x,y,z)\in X$, direction of flight $\Om\in\mathbb{S}^2$, and time $t>0$. We consider the linear transport equation
\begin{equation}
\label{eq:boltzmann}
\frac{1}{c}\del_t\Psi
+\Om\cdot\nabla_{\x}\Psi
+\sigmat\Psi
=
\sigmas S[\Psi]+Q,
\qquad
\x\in X,\quad
\Om\in\mathbb{S}^2,\quad
t>0,
\end{equation}
where $\sigmat=\sigmat(\x)$, $\sigmas=\sigmas(\x)$, and
$\sigmaa=\sigmat-\sigmas$ are the total, scattering, and absorption cross sections, respectively, and $Q=Q(\x,\Om,t)$ is a prescribed source.

We assume isotropic scattering and define
\begin{equation}
\label{eq:isotropic_scattering}
\langle\Psi\rangle(\x,t)
=
\int_{\mathbb{S}^2}\Psi(\x,\Om,t)\,d\Om,
\qquad
S[\Psi]
=
\frac{\langle\Psi\rangle}{4\pi}.
\end{equation}
The source-accounting arguments below extend directly to more general linear scattering operators. The constant $c>0$ is the particle speed, and we set $c=1$ for the remainder of the paper.

Equation \eqref{eq:boltzmann} is supplemented by the initial condition
\begin{equation}
\label{eq: IC}
\Psi(\x,\Om,0)
=
\Psi_0(\x,\Om),
\qquad
\x\in X,\quad
\Om\in\mathbb{S}^2,
\end{equation}
and the inflow boundary condition
\begin{equation}
\label{eq: BC}
\Psi(\x,\Om,t)
=
G(\x,\Om,t),
\qquad
\x\in\partial X,\quad
\Om\cdot\bm{n}(\x)<0,
\end{equation}
where $\Psi_0$ and $G$ are prescribed and $\bm{n}(\x)$ is the outward unit normal.

A basic collision-based hybrid decomposition separates the angular flux into uncollided and collided components,
$\Psi=\Psiu+\Psic$, satisfying
\begin{subequations}
\label{eq:split}
\begin{align}
\del_t\Psiu
+\Om\cdot\nabla_{\x}\Psiu
+\sigmat\Psiu
&=
Q,
\label{eq:uncollided}
\\
\del_t\Psic
+\Om\cdot\nabla_{\x}\Psic
+\sigmat\Psic
&=
\frac{\sigmas}{4\pi}
\left(
\langle\Psiu\rangle+\langle\Psic\rangle
\right).
\label{eq:collided}
\end{align}
\end{subequations}
The initial and inflow data are assigned to $\Psiu$, so summing
\eqref{eq:uncollided} and \eqref{eq:collided} recovers
\eqref{eq:boltzmann}. The motivation for this split is computational. The scatter-free equation \eqref{eq:uncollided} can be solved accurately by particle ray tracing, while the smoother but more strongly coupled collided contribution can be approximated with a lower-resolution deterministic method. The hybrid is beneficial when this division yields a better cost--accuracy tradeoff than either component method alone. Related deterministic--deterministic decompositions have also been used, for example by coupling high- and low-accuracy $S_N$ solves \cite{crockatt2017arbitrary,crockatt2020improvements}.

\subsection{Collision-order decomposition}

The uncollided/collided split is most naturally understood through a decomposition by collision order. Write
\begin{equation}
\label{eq:collision_sum}
\Psi
=
\sum_{n=0}^{\infty}\Psi_n,
\end{equation}
where $\Psi_n$ denotes the angular flux associated with particles that have undergone exactly $n$ scattering events since their birth or since the beginning of the current time step. The collision-order components satisfy
\begin{align}
\partial_t\Psi_0
+\Om\cdot\nabla_{\x}\Psi_0
+\sigmat\Psi_0
&=
Q,
\label{eq:collision_zero}
\\
\partial_t\Psi_n
+\Om\cdot\nabla_{\x}\Psi_n
+\sigmat\Psi_n
&=
\sigmas S[\Psi_{n-1}],
\qquad n\geq 1.
\label{eq:collision_n}
\end{align}
Initial and inflow data are assigned to $\Psi_0$. A scattering event removes particles from order $n-1$ through the scattering contribution contained in $\sigmat\Psi_{n-1}$ and reinjects their expected angular distribution as the source for order $n$. Summing \eqref{eq:collision_zero} and \eqref{eq:collision_n} over all collision orders recovers the original transport equation.

The uncollided/collided method corresponds to
\begin{align}
\Psi
=
\Psi_0+\sum_{n=1}^{\infty}\Psi_n.
\end{align}
The fixed scatter-limit method instead selects a nonnegative integer $N_s$ and separates
\begin{equation}
\label{eq:fixed_ns_split}
\Psi
=
\sum_{n=0}^{N_s-1}\Psi_n
+\Psi_{N_s}
+\sum_{n=N_s+1}^{\infty}\Psi_n.
\end{equation}
The first group contains particles whose scattering histories are sampled explicitly before the scatter limit is reached. The middle component contains particles that have reached the limit and are subsequently advanced along a scatter-free, totally attenuated trajectory. The remaining high-scatter tail is reconstructed deterministically from the scattering source generated by that trajectory.

For $N_s\geq 1$, define
\[
\Psi_{<N_s}
=
\sum_{n=0}^{N_s-1}\Psi_n,
\qquad
\Psi_{>N_s}
=
\sum_{n=N_s+1}^{\infty}\Psi_n.
\]
Summing the appropriate collision-order equations gives
\begin{subequations}
\label{eq:fixed_ns_equations}
\begin{align}
\partial_t\Psi_{<N_s}
+\Om\cdot\nabla_{\x}\Psi_{<N_s}
+\sigmat\Psi_{<N_s}
&=
Q+\sigmas S[\Psi_{<N_s}]
-\sigmas S[\Psi_{N_s-1}],
\label{eq:low_ns}
\\
\partial_t\Psi_{N_s}
+\Om\cdot\nabla_{\x}\Psi_{N_s}
+\sigmat\Psi_{N_s}
&=
\sigmas S[\Psi_{N_s-1}],
\label{eq:exact_ns}
\\
\partial_t\Psi_{>N_s}
+\Om\cdot\nabla_{\x}\Psi_{>N_s}
+\sigmat\Psi_{>N_s}
&=
\sigmas S[\Psi_{>N_s}]
+\sigmas S[\Psi_{N_s}].
\label{eq:tail_ns}
\end{align}
\end{subequations}
Their sum is again equivalent to \eqref{eq:boltzmann}.

Equation \eqref{eq:low_ns} aggregates collision orders zero through $N_s-1$. Its final term removes the scattering contribution that would create order $N_s$, because this contribution is transferred instead to the source in \eqref{eq:exact_ns}. The component $\Psi_{N_s}$ then streams with total attenuation and no in-component scattering source. Physically, total attenuation removes both absorbed particles and particles that would undergo their next scattering event. Rather than sampling that next event, the method records its expected contribution through $\sigmas S[\Psi_{N_s}]$, which becomes the source for the deterministic high-scatter equation \eqref{eq:tail_ns}.

The case $N_s=0$ is interpreted separately. Particles enter the scatter-free component immediately, so the resulting system reduces to the uncollided/collided decomposition \eqref{eq:split}. No quantity $\Psi_{-1}$ is required.

Although \eqref{eq:fixed_ns_equations} provides a useful balance-law interpretation, it is not a closed three-equation deterministic system. In particular, the source
$\sigmas S[\Psi_{N_s-1}]$ cannot generally be recovered from the aggregate
$\Psi_{<N_s}$ without resolving the individual collision orders
$\Psi_0,\ldots,\Psi_{N_s-1}$. A particle implementation already carries this missing information in a compact form: each particle can store its current collision count. The handoff from \eqref{eq:low_ns} to \eqref{eq:exact_ns} can therefore be performed directly when a sampled scattering event increases that count to $N_s$. The fixed-$N_s$ decomposition is consequently much more natural as a particle algorithm than as a reduced deterministic PDE system.

Over one time step, the corresponding MC--$S_N$ algorithm can be summarized as follows:
\begin{enumerate}
    \item Sample particles from the source and prescribed data, or inherit them from the preceding remapping step. Initialize their collision counters at zero.

    \item While a particle has experienced fewer than $N_s$ scatterings, sample scattering events at rate $\sigmas$, account for absorption through $\sigmaa$, and increment the collision counter after each sampled scattering.

    \item Once the counter reaches $N_s$, stop sampling scattering events. Advance the particle along a scatter-free trajectory with total attenuation $\sigmat$, and separately tally its contribution to $\langle\Psi_{N_s}\rangle$.

    \item Use $\sigmas S[\Psi_{N_s}]$ as the source for the deterministic solve of \eqref{eq:tail_ns}.

    \item Combine the particle and deterministic solutions and construct the particle population used at the beginning of the next time step.
\end{enumerate}
For $N_s=0$, particles enter the third step immediately. The particle algorithm thus performs the transfer between the explicitly scattering and scatter-free components without requiring the separate solution of every collision-order equation.

\subsection{Labeled-particle formulation}

The fixed-$N_s$ construction reveals that the hybrid method uses two distinct particle propagation modes. The first mode samples scattering explicitly; the second suppresses scattering and converts the missing scattered contribution into a deterministic source. Collision count is one convenient criterion for switching between these modes, but it is not essential to the source accounting.

To express this more general structure, assign each particle a computational label
\[
\ell\in\{\Mlabel,\Hlabel\},
\]
and decompose the angular flux as
\[
\Psi
=
\Psi_{\Mlabel}
+\Psi_{\Hlabel}
+\Psi_{\Dlabel}.
\]
The labels have the following interpretations:
\begin{itemize}
    \item $\Mlabel$ denotes particles in explicit MC mode. These particles sample scattering at rate $\sigmas$ and are attenuated by absorption at rate $\sigmaa$.

    \item $\Hlabel$ denotes hybridized particles. These particles do not sample scattering and instead stream with total attenuation $\sigmat$. Their track-length density generates the deterministic scattering source.

    \item $\Dlabel$ denotes the deterministic contribution produced by scattering from the hybridized particle population.
\end{itemize}

A formal balance for these components is
\begin{subequations}
\label{eq:labeled_pde}
\begin{align}
\partial_t\Psi_{\Mlabel}
+\Om\cdot\nabla_{\x}\Psi_{\Mlabel}
+\sigmat\Psi_{\Mlabel}
&=
\sigmas S[\Psi_{\Mlabel}]
+Q_{\Mlabel}
-\mathcal{P}_{\Mlabel\to\Hlabel}[\Psi_{\Mlabel}]
+\mathcal{P}_{\Hlabel\to\Mlabel}[\Psi_{\Hlabel}],
\label{eq:labeled_m}
\\
\partial_t\Psi_{\Hlabel}
+\Om\cdot\nabla_{\x}\Psi_{\Hlabel}
+\sigmat\Psi_{\Hlabel}
&=
Q_{\Hlabel}
+\mathcal{P}_{\Mlabel\to\Hlabel}[\Psi_{\Mlabel}]
-\mathcal{P}_{\Hlabel\to\Mlabel}[\Psi_{\Hlabel}],
\label{eq:labeled_h}
\\
\partial_t\Psi_{\Dlabel}
+\Om\cdot\nabla_{\x}\Psi_{\Dlabel}
+\sigmat\Psi_{\Dlabel}
&=
\sigmas S[\Psi_{\Dlabel}]
+\sigmas S[\Psi_{\Hlabel}].
\label{eq:labeled_d}
\end{align}
\end{subequations}
Here $Q_{\Mlabel}$ and $Q_{\Hlabel}$ specify how newly introduced particles are labeled, with
$
Q_{\Mlabel}+Q_{\Hlabel}=Q.
$
The initial and inflow data are partitioned in the same manner. The transfer operators
$\mathcal{P}_{\Mlabel\to\Hlabel}$ and
$\mathcal{P}_{\Hlabel\to\Mlabel}$ remove particles from one labeled population and insert the same surviving phase-space density into the other.

Summing \eqref{eq:labeled_m}--\eqref{eq:labeled_d} cancels the transfer terms and gives
\[
\partial_t\Psi
+\Om\cdot\nabla_{\x}\Psi
+\sigmat\Psi
=
\sigmas
S\!\left[
\Psi_{\Mlabel}
+\Psi_{\Hlabel}
+\Psi_{\Dlabel}
\right]
+Q,
\]
which is precisely \eqref{eq:boltzmann}. This identity makes the source accounting explicit. Scattering from $\Psi_{\Mlabel}$ is represented within the MC equation, while scattering from $\Psi_{\Hlabel}$ is represented only through the source in \eqref{eq:labeled_d}. The transfer operators merely change how the surviving particle density is propagated and do not create or remove physical particle density.

The operators $\mathcal{P}$ should be interpreted primarily as bookkeeping notation. For switching policies that depend only on the current position, direction, time, or material, they may be represented as ordinary phase-space transfer operators. Policies depending on collision count or other history variables act instead on an augmented particle state containing those variables. In an MC implementation, both cases reduce to simple decisions made along each particle history.

The fixed scatter-limit method is recovered by initializing particles with
$\ell=\Mlabel$ and collision counter $n=0$, then switching to
$\ell=\Hlabel$ when $n=N_s$. More general policies may use any information available during a history, including the current cell or material, optical depth since birth, particle weight, local deterministic resolution, proximity to a detector, an estimated MC variance, or the relative cost of the particle and deterministic stages.

A policy may also return a surviving particle from $\Hlabel$ to $\Mlabel$. This does not double-count scattering. During the interval in which the particle carries the $\Hlabel$ label, its weight is attenuated by $\sigmat$. The portion removed by scattering is represented by the source $\sigmas S[\Psi_{\Hlabel}]$, while the surviving weight represents particles that experienced no interaction during that interval. If the survivor is subsequently returned to explicit MC mode, only its future scattering events are sampled.

Figure \ref{fig:hybrid-split-schematics} illustrates the progression from the original uncollided/collided decomposition to the fixed scatter-count method and finally to general label-based switching.

\begin{figure*}[t]
  \centering

  \begin{subfigure}[t]{0.32\textwidth}
    \centering
    \resizebox{\linewidth}{!}{%
      \begin{tikzpicture}[x=1cm,y=1cm,line cap=round,line join=round]
        \fill[softgray] (0,0) rectangle (5.25,4.25);
        \draw[gmcNavy,thick] (0,0) rectangle (5.25,4.25);

        \fill[gmcGold] (0.55,2.125) circle (2.2pt);
        \draw[very thick,accentblue]
          (0.55,2.125) -- (3.05,1.875);
        \fill[accentblue] (3.05,1.875) circle (2.3pt);

        \foreach \r in {0.35,0.65,0.95}{
          \draw[accentgreen,very thick]
            (3.05,1.875) circle (\r);
        }
      \end{tikzpicture}%
    }
    \caption{Original MC--deterministic hybrid: the uncollided component is treated by scatter-free MC (blue), and the collided component is treated deterministically (green).}
    \label{fig:split-deterministic}
  \end{subfigure}
  \hfill
  \begin{subfigure}[t]{0.32\textwidth}
    \centering
    \resizebox{\linewidth}{!}{%
      \begin{tikzpicture}[x=1cm,y=1cm,line cap=round,line join=round]
        \fill[softgray] (0,0) rectangle (5.25,4.25);
        \draw[gmcNavy,thick] (0,0) rectangle (5.25,4.25);

        \fill[gmcGold] (0.45,2.025) circle (2.2pt);

        \draw[dashed,very thick,accentred]
          (0.45,2.025) -- (1.15,2.625)
          -- (1.82,1.775) -- (2.48,2.395);
        \fill[accentred] (1.15,2.625) circle (1.8pt);
        \fill[accentred] (1.82,1.775) circle (1.8pt);
        \fill[accentred] (2.48,2.395) circle (1.8pt);

        \draw[very thick,accentblue]
          (2.48,2.395) -- (3.55,2.055);
        \fill[accentblue] (3.55,2.055) circle (2.3pt);

        \foreach \r in {0.35,0.65,0.95}{
          \draw[accentgreen,very thick]
            (3.55,2.055) circle (\r);
        }
      \end{tikzpicture}%
    }
    \caption{Fixed scatter-count hybrid: orders below $N_s$ are sampled explicitly (red), the order-$N_s$ component is streamed without sampled scattering (blue), and its scattered tail is treated deterministically (green).}
    \label{fig:split-scatter-count}
  \end{subfigure}
  \hfill
  \begin{subfigure}[t]{0.32\textwidth}
    \centering
    \resizebox{\linewidth}{!}{%
      \begin{tikzpicture}[x=1cm,y=1cm,line cap=round,line join=round]
        \fill[softgray] (0,0) rectangle (5.25,4.25);
        \draw[gmcNavy,thick] (0,0) rectangle (5.25,4.25);

        \fill[gmcGold] (0.45,2.10) circle (2.3pt);

        \draw[dashed,very thick,accentred]
          (0.45,2.10) -- (1.05,2.70) -- (1.62,2.15);
        \fill[accentred] (1.05,2.70) circle (1.9pt);

        \draw[very thick,accentblue]
          (1.62,2.15) -- (2.55,2.70);

        \foreach \r in {0.22,0.42,0.62}{
          \draw[accentgreen,very thick]
            (2.55,2.70) circle (\r);
        }

        \draw[dashed,very thick,accentred]
          (2.55,2.70) -- (3.10,2.05) -- (3.72,2.35);
        \fill[accentred] (3.10,2.05) circle (1.9pt);

        \draw[very thick,accentblue]
          (3.72,2.35) -- (4.58,1.55);

        \foreach \r in {0.22,0.42,0.62}{
          \draw[accentgreen,very thick]
            (4.58,1.55) circle (\r);
        }

        \draw[dashed,very thick,accentred]
          (4.58,1.55) -- (4.95,0.90);
        \fill[accentred] (4.95,0.90) circle (1.9pt);
      \end{tikzpicture}%
    }
    \caption{General labeled-particle hybrid: a history may switch between explicit-scattering MC segments $\Psi_{\Mlabel}$ (red) and hybridized scatter-free segments $\Psi_{\Hlabel}$ (blue), with the latter generating the deterministic contribution $\Psi_{\Dlabel}$ (green).}
    \label{fig:split-general-switching}
  \end{subfigure}

  \caption{Schematic comparison of the hybrid decompositions. Dashed red trajectories indicate explicitly sampled scattering histories, solid blue trajectories indicate scatter-free particle transport, and green symbols indicate the deterministic response generated by the corresponding particle tally. In the label-based formulation, the green symbols represent sources accumulated along the blue segments rather than sources localized only at their endpoints.}
  \label{fig:hybrid-split-schematics}
\end{figure*}

\subsection{Relabeling between time steps}

The labels $\Mlabel$, $\Hlabel$, and $\Dlabel$ are bookkeeping devices for the numerical representation of the angular flux; they do not correspond to distinct physical particle species. During a time step, particles may switch between $\Mlabel$ and $\Hlabel$ whenever the chosen handoff policy prescribes it. The relabeling discussed in this subsection is different: it is the end-of-step reconstruction in which the deterministic contribution is converted back into particle form. In the present implementation, this reconstruction is carried out after every time step, even in calculations where a final remap is not technically required.

Relabeling is not required for mathematical consistency of the $\Mlabel/\Hlabel/\Dlabel$ decomposition. If the component equations are advanced exactly, then the sum $\Psi_{\Mlabel}+\Psi_{\Hlabel}+\Psi_{\Dlabel}$ remains the transport solution whether or not any end-of-step reset is performed. Its main role is practical. Relabeling moves solution stored in $\Dlabel$ back into the particle-carried $\Mlabel$ and $\Hlabel$ representations, refreshes the particle population, and keeps the stochastic part from becoming progressively too small over repeated steps. This is particularly useful when the deterministic clean-up solve is intentionally kept cheap: frequent relabeling lets that lower-accuracy solve act as a temporary representation between particle steps rather than as the dominant long-time carrier of the solution.

To make this concrete, consider first a particle that has entered the hybridized state $\Hlabel$. While it carries this label, its next scattering event is not sampled explicitly. Instead, the corresponding scattered contribution is represented by the source $\sigmas S[\Psi_{\Hlabel}]$ in \eqref{eq:labeled_d}. For constant $\sigmas$, the probability that no further scattering occurs during an interval of length $\tau$ is
\begin{equation}
\label{eq:h-label-survival}
\mathbb{P}
\left\{
\text{no scattering during }[t,t+\tau]
\right\}
=
e^{-\sigmas\tau}.
\end{equation}
The complementary probability $1-e^{-\sigmas\tau}$ corresponds to at least one additional scattering along that specified interval and is represented through the deterministic source term. In an infinite homogeneous and purely scattering domain, these probabilities will roughly correspond to the number of particles tracked under the corresponding labels. In general domain, leakage, absorption, and interactions between cells complicate this slightly, but the trend remains.

For the fixed-$N_s$ policy, let $T_{N_s+1}$ denote the time of the $(N_s+1)$st scattering event. A history remains in the particle-resolved part of the decomposition only while it has undergone at most $N_s$ scatterings. For constant $\sigmas$,
\begin{equation}
\label{eq:particle-stage-survival}
\mathbb{P}\left\{T_{N_s+1}>\tau\right\}
=
e^{-\sigmas\tau}
\sum_{j=0}^{N_s}
\frac{(\sigmas\tau)^j}{j!}.
\end{equation}
For any fixed $N_s$, this probability decays exponentially up to the finite polynomial factor. Increasing $N_s$ delays the transfer to the deterministic component, but along trajectories that remain in scattering material long enough it does not prevent it.

If the scattering cross section varies spatially and satisfies $
0<\sigmas^{\min}
\leq
\sigmas(\x)
\leq
\sigmas^{\max},
$ then the transition process is bounded by homogeneous scattering processes with rates $\sigmas^{\min}$ and $\sigmas^{\max}$. The corresponding survival probability is therefore bounded by
\begin{align}
e^{-\sigmas^{\max}\tau}
\sum_{j=0}^{N_s}
\frac{(\sigmas^{\max}\tau)^j}{j!}
\leq
\mathbb{P}\left\{T_{N_s+1}>\tau\right\} 
\leq
e^{-\sigmas^{\min}\tau}
\sum_{j=0}^{N_s}
\frac{(\sigmas^{\min}\tau)^j}{j!}.
\label{eq:variable-rate-survival}
\end{align}
Thus, the same qualitative decay holds conditionally along sufficiently long trajectories through material where the scattering rate is bounded away from zero.

The issue is therefore practical rather than one of consistency. A deterministic clean-up solve is typically chosen because it is cheaper than the particle stage and can therefore be run at lower angular or spatial resolution. Without relabeling, repeated time steps can shift a growing share of the solution into this inexpensive deterministic representation while the particle-resolved component carries only a small correction. Relabeling counters that trend by rebuilding particle-resolved transport from the end-of-step solution, and it also permits the total number of carried particles to be prescribed. This could be done by sampling particles from the distribution defined by $\Psi_\Dlabel^n$ and adding them to the particles in the system before propagating from $t_n$ to $t_{n+1}$. To use existing implementations, we instead solve a relabeling equation 
    \begin{equation}
\partial_t\Psi_{\mathrm{R}}
+\Om\cdot\nabla_{\x}\Psi_{\mathrm{R}}
+\sigmat\Psi_{\mathrm{R}}
= Q(\Psi_\Mlabel,\Psi_\Hlabel,\Psi_\Dlabel),
\end{equation}
with different versions of the RHS-source about to be discussed in the remainder of this section.
This equation is solved via Monte Carlo in hybrid mode, since it is scatter-free, but has attenuation according to $\sigmat$. We solve on $[t_{n-1},t_n]$ assuming $\Psi_\Mlabel,\Psi_\Hlabel$ and $\Psi_\Dlabel$ are already known on that interval. The particles obtained from this solve, propagated to $t_n$, are then added to or replace some of the existing family of particles while $\Psi_\Dlabel(t_n)$ is set to zero before the next time step.

For clarity, first consider the fixed-$N_s$ policy with one-way transfer from $\Mlabel$ to $\Hlabel$. Let
\begin{equation}
\label{eq:h-entry-source}
Q_{\Mlabel\to\Hlabel}
=
\sigmas S[\Psi_{N_s-1}]
\end{equation}
denote the source that creates hybridized particles when the scatter limit is reached. The hybridized and deterministic components satisfy
\begin{subequations}
\label{eq:h-d-relabel-identities}
\begin{align}
\partial_t\Psi_{\Hlabel}
+\Om\cdot\nabla_{\x}\Psi_{\Hlabel}
+\sigmat\Psi_{\Hlabel}
&=
Q_{\Mlabel\to\Hlabel},
\label{eq:h-relabel-identity}
\\
\partial_t\Psi_{\Dlabel}
+\Om\cdot\nabla_{\x}\Psi_{\Dlabel}
+\sigmat\Psi_{\Dlabel}
&=
\sigmas S[\Psi_{\Hlabel}]
+\sigmas S[\Psi_{\Dlabel}].
\label{eq:d-relabel-identity}
\end{align}
\end{subequations}
These equations expose three natural relabeling strategies. The present implementation performs a relabeling step after every time step, but the same source accounting permits different choices depending on which components are rebuilt and which are retained.

\emph{Relabel only the deterministic component}
A scatter-free particle solve of
\begin{equation}
\label{eq:d-only-relabel}
\partial_t\Psi_{\mathrm{R},\Dlabel}
+\Om\cdot\nabla_{\x}\Psi_{\mathrm{R},\Dlabel}
+\sigmat\Psi_{\mathrm{R},\Dlabel}
=
\sigmas S[\Psi_{\Hlabel}]
+\sigmas S[\Psi_{\Dlabel}],
\end{equation}
with zero initial and inflow data, reconstructs
$\Psi_{\mathrm{R},\Dlabel}(\cdot,\cdot,t_{n+1})
=
\Psi_{\Dlabel}(\cdot,\cdot,t_{n+1}).$
The existing $\Mlabel$ and $\Hlabel$ particles are retained, while particles sampled from \eqref{eq:d-only-relabel} are added to them. At the beginning of the next step, the retained and reconstructed particles may be assigned to $\Mlabel$ or $\Hlabel$ according to the chosen switching policy.

This is the relabeling strategy used in the earlier MC--DG hybrid\cite{krotz_2024}. It is exact at the continuous level, but it is additive: the particles representing $\Psi_{\Dlabel}$ are appended to the surviving particle population. The resulting total particle count depends on the number of particles retained from previous steps and is therefore difficult to prescribe in advance.

\emph{Relabel the hybridized and deterministic components jointly}
Adding \eqref{eq:h-relabel-identity} and \eqref{eq:d-relabel-identity} gives
\begin{equation}
\label{eq:hd-only-relabel}
\begin{split}
\partial_t\Psi_{\mathrm{R},\Hlabel\Dlabel}
+\Om\cdot\nabla_{\x}\Psi_{\mathrm{R},\Hlabel\Dlabel}
+\sigmat\Psi_{\mathrm{R},\Hlabel\Dlabel}
={}&
Q_{\Mlabel\to\Hlabel}
+
\sigmas S[\Psi_{\Hlabel}]
+\sigmas S[\Psi_{\Dlabel}].
\end{split}
\end{equation}
With zero initial and inflow data,
$
\Psi_{\mathrm{R},\Hlabel\Dlabel}(\cdot,\cdot,t_{n+1})
=
\Psi_{\Hlabel}(\cdot,\cdot,t_{n+1})
+
\Psi_{\Dlabel}(\cdot,\cdot,t_{n+1}).
$
In this case, the existing $\Mlabel$ particles are retained, while the old $\Hlabel$ particles and deterministic solution are discarded and replaced by the new particle population.

The handoff source $Q_{\Mlabel\to\Hlabel}$ is essential. The source
$\sigmas S[\Psi_{\Hlabel}+\Psi_{\Dlabel}]$ alone reconstructs only
$\Psi_{\Dlabel}$; it does not reconstruct the hybridized particles that have not yet undergone their next scattering event.

Because both $\Psi_{\Hlabel}$ and $\Psi_{\Dlabel}$ are replaced, the number of replacement particles may be chosen in advance. For example, given a desired total particle budget $N_p$, one may retain $N_{\Mlabel}$ explicit particles and sample
\[
N_{\mathrm{R}}
=
N_p-N_{\Mlabel}
\]
particles from the source in \eqref{eq:hd-only-relabel}. This gives direct control over the total number of particles carried into the next step.

\emph{Relabel the complete solution.}
Summing \eqref{eq:labeled_m}--\eqref{eq:labeled_d} eliminates the handoff terms and yields
\begin{equation}
\label{eq:total-labeled-equation}
\partial_t\Psi
+\Om\cdot\nabla_{\x}\Psi
+\sigmat\Psi
=
Q
+
\sigmas S[
\Psi_{\Mlabel}
+\Psi_{\Hlabel}
+\Psi_{\Dlabel}
].
\end{equation}
After the right-hand side has been computed, the complete solution can therefore be reconstructed through the scatter-free problem
\begin{subequations}
\label{eq:full-relabeling-problem}
\begin{align}
\partial_t\Psi_{\mathrm{R}}
+\Om\cdot\nabla_{\x}\Psi_{\mathrm{R}}
+\sigmat\Psi_{\mathrm{R}}
&=
Q
+
\sigmas S[
\Psi_{\Mlabel}
+\Psi_{\Hlabel}
+\Psi_{\Dlabel}
],
\label{eq:full-relabeling-equation}
\\
\Psi_{\mathrm{R}}(\x,\Om,t_n)
&=
\Psi^n(\x,\Om),
\label{eq:full-relabeling-initial}
\\
\Psi_{\mathrm{R}}(\x,\Om,t)
&=
G(\x,\Om,t),
&&
\x\in\partial X,\quad
\Om\cdot\bm{n}(\x)<0.
\label{eq:full-relabeling-boundary}
\end{align}
\end{subequations}
At the continuous level,
\begin{equation}
\label{eq:full-relabeling-identity}
\Psi_{\mathrm{R}}(\cdot,\cdot,t_{n+1})
=
\Psi_{\Mlabel}(\cdot,\cdot,t_{n+1})
+
\Psi_{\Hlabel}(\cdot,\cdot,t_{n+1})
+
\Psi_{\Dlabel}(\cdot,\cdot,t_{n+1}).
\end{equation}
All previous particle and deterministic representations are discarded and replaced by a single particle population sampled from \eqref{eq:full-relabeling-problem}. Its size can be fixed directly at the prescribed particle budget.

More generally, any subset of components may be reconstructed, provided that the relabeling equation includes the complete source that generates that subset. A component included in the reconstruction must be discarded afterward; a component excluded from the reconstruction must be retained. This prevents either omission or double counting. In particular,
\begin{center}
\begin{tabular}{lll}
\hline
Reconstructed component
&
Required scatter-free source
&
Representation retained
\\
\hline
$\Psi_{\Dlabel}$
&
$\sigmas S[\Psi_{\Hlabel}+\Psi_{\Dlabel}]$
&
$\Psi_{\Mlabel},\Psi_{\Hlabel}$
\\
$\Psi_{\Hlabel}+\Psi_{\Dlabel}$
&
$Q_{\Mlabel\to\Hlabel}
+\sigmas S[\Psi_{\Hlabel}+\Psi_{\Dlabel}]$
&
$\Psi_{\Mlabel}$
\\
$\Psi_{\Mlabel}+\Psi_{\Hlabel}+\Psi_{\Dlabel}$
&
$Q+\sigmas S[\Psi_{\Mlabel}+\Psi_{\Hlabel}+\Psi_{\Dlabel}]$
&
none
\\
\hline
\end{tabular}
\end{center}
The appropriate initial and inflow data must also be included whenever the reconstructed subset contains contributions originating from those data.

The additive reconstruction of $\Psi_{\Dlabel}$ is less convenient for QMC. It preserves particle histories generated in previous steps and appends a separately sampled population representing the deterministic component. The resulting union is not a single low-discrepancy point set, and its size varies with particle survival, boundary leakage, and population-control decisions. Repeated additions therefore make both the particle budget and the effective QMC construction difficult to control.

Jointly replacing $\Psi_{\Hlabel}+\Psi_{\Dlabel}$, or replacing the complete solution, avoids this problem. The replacement population can be generated with a prescribed number of samples from one low-discrepancy point set. The existing $\Mlabel$ particles may either be retained, with the remaining particle budget allocated to \eqref{eq:hd-only-relabel}, or discarded together with the other components so that the complete budget is assigned to \eqref{eq:full-relabeling-problem}.

All of these relabeling calculations are scatter-free. Once a source contribution, birth location, birth time, and initial direction have been selected, a relabeling particle follows a single straight trajectory until it reaches the end of the time step or exits the domain. No additional collision locations or post-collision directions are sampled.

\subsection{Quasi-Monte Carlo sampling}
\label{sec:qmc}

Quasi-Monte Carlo (QMC) methods replace independent pseudorandom samples by low-discrepancy point sets on a fixed-dimensional unit cube \cite{halton1960,niederreiter1992,caflisch1998,lemieux2009}. In the present implementation, Halton points are used only for the source-component, birth-location, birth-time, and initial-direction samples. Scattering distances and post-scatter directions remain pseudorandom. Hence the relevant issue is not that the implemented Halton point changes dimension from one history to the next; rather, each fixed-dimensional low-discrepancy birth sample is followed by a history-dependent amount of additional pseudorandom collision sampling.

The labeled hybrid limits this superimposed variability. Under a fixed-$N_s$ policy, each Halton birth sample is followed by at most $N_s$ explicitly sampled material scatterings before the particle enters the scatter-free $\Hlabel$ state. The relabeling calculation is likewise scatter-free. The hybrid therefore does not change the dimension of the implemented Halton source map; instead, it bounds the amount of pseudorandom collision variability layered on top of that fixed-dimensional low-discrepancy sampling. This is the empirical interpretation used below when discussing the QMC results, and we do not claim a general convergence theorem from it.

In the present calculations, the existing inverse-CDF and measure-preserving sampling maps are left unchanged, the Halton sequence is used directly with no shuffling, scrambling, skipping, or leaping, and no randomized QMC is added. Randomized QMC could be used for uncertainty quantification \cite{owen1997}, but here we report fitted empirical slopes rather than randomized-QMC confidence intervals.
\section{Implementation details}\label{sec:implementation_qmc}
This section will briefly outline how the individual algorithmic pieces required for this work were implemented.
\subsection{Particle-based simulation}
The method is implemented in MC/DC \cite{mcdc}. Each particle carries a computational label $\ell\in\{\Mlabel,\Hlabel\}$ and, when required by the switching policy, one or more auxiliary counters. Ray tracing, event handling, and track-length tallying follow the standard MC/DC workflow; the additional ingredients are the labeled handoff, the deterministic scattering-source tally generated from $\Hlabel$, and the final scatter-free remap. We therefore describe the implementation at the level of particle events and tallies rather than reproduce line-by-line pseudocode.

The particle representation is
\begin{equation}\label{eq:particle_representation}
\Psi^{MC}(\x,\Om,t)\approx\sum_{\pi\in\Pi_t}w_\pi(t)\delta(\x-\x_\pi(t))\delta(\Om-\Om_\pi(t)),
\end{equation}
where $\Pi_t$ is the set of particles alive at time $t$, and $w_\pi$, $\x_\pi$, and $\Om_\pi$ are the particle weight, position, and direction. For a spatial cell $C$ and a time interval $I$, scalar-flux tallies are formed with a track-length estimator,
\begin{equation}\label{eq:track_length_estimator}
{\mcint{\Psi}}_C\approx \frac{1}{|C|\,|I|}\sum_\pi\int_I w_\pi(t)\mathbf{1}_{C}(\x_\pi(t))\,dt,
\end{equation}
with the integral accumulated over straight-line segments. In the fixed-$N_s$ version, separate tallies are maintained for the pre-limit segments and the post-limit segments. In the general labeled version, the same separation is by label: $\Mlabel$ segments are ordinary MC contributions, while $\Hlabel$ segments produce the deterministic scattering source through $\sigmas S[\Psi_\Hlabel]$.

Particles introduced by a volumetric source are sampled from the normalized density
\begin{equation}\label{eq:source_density}
q(\x,\Om,t)=\frac{Q(\x,\Om,t)}{\int_{X\times\mathbb{S}^2\times I}Q(\x,\Om,t)\,d\x\,d\Om\,dt}.
\end{equation}
Particle weights are assigned evenly so that their sum matches the total source.
Initial and inflow boundary data can be represented by analogous volume or surface source constructions. The numerical examples considered here use zero initial data and vacuum boundaries, that is, zero incoming flux on $\partial X$. 

While a particle carries the label $\ell=\Mlabel$, absorption is handled by implicit capture. If the particle traverses a straight segment of length $s_{\mathrm{seg}}$, its weight changes according to
\begin{equation}\label{eq:m_weight}
w_{\mathrm{out}}
=
w_{\mathrm{in}}
\exp\!\left(
-\int_0^{s_{\mathrm{seg}}}\sigmaa(\x_\pi+r\Om_\pi)\,dr
\right).
\end{equation}
A candidate material scattering is generated by sampling an optical depth
$\tau=-\log(1-u)$ and solving
\begin{equation}\label{eq:scatter_distance}
\int_0^{s_{\mathrm{sc}}}\sigmas(\x_\pi+r\Om_\pi)\,dr=\tau.
\end{equation}
In a homogeneous material this reduces to ordinary exponential sampling with rate $\sigmas$; in piecewise-constant media MC/DC accumulates optical depth segment by segment until the sampled value is reached or the trajectory is interrupted by a material interface, cell face, boundary, or step end. The particle is then advanced to the nearest such event. If the sampled scattering occurs first, the outgoing direction is resampled from the physical scattering kernel, isotropically in the present tests, and the counters relevant to the switching policy are updated.

For the fixed-$N_s$ calculations, the switching state is just the total number of material scatterings since particle birth or, after remapping, since the beginning of the current time step. More general labeled policies use the same event information but a different update rule. For example, a particle may switch to $\Hlabel$ as soon as it begins left-moving transport, or only after a material-local counter, reset when the particle enters a new material, reaches the threshold assigned to that material. These variants do not require different transport kernels; they only change when the label is updated.

While a particle carries the label $\ell=\Hlabel$, the trajectory is streamed without sampled scattering and the weight is attenuated with the total cross section,
\begin{equation}\label{eq:h_weight}
w_{\mathrm{out}}
=
w_{\mathrm{in}}
\exp\!\left(
-\int_0^{s_{\mathrm{seg}}}\sigmat(\x_\pi+r\Om_\pi)\,dr
\right).
\end{equation}
The corresponding track-length contribution is stored separately and provides the estimator for $\langle\Psi_{\Hlabel}\rangle$. In the isotropic setting considered here, the deterministic source passed to the $S_N$ solve is therefore $(\sigmas/4\pi)\langle\Psi_{\Hlabel}\rangle$. Surviving particles may remain in $\Hlabel$ until the end of the step or may be returned to $\Mlabel$ when the chosen policy prescribes relabeling across direction or material changes. For $N_s=0$, particles are initialized in $\Hlabel$ immediately; for $N_s=\infty$, they remain in $\Mlabel$ for the entire step and no deterministic clean-up is required.

At the end of the step, the deterministic clean-up and remap follow the same structure described above: the hybridized tally supplies the source for the $S_N$ solve, and a final scatter-free MC/DC remap reconstructs the particle population used at the next step. For the present QMC calculations, this replacement-style remap is valuable because it keeps the particle budget prescribed and regenerates the next-step particles from a single low-discrepancy point set. In the equilibrium calculations reported below, this relabeling solve is applied once after the single step deterministic solve. 

\subsection{The deterministic $S_N$--DG clean-up}
The deterministic stage uses the same $S_N$--DG discretization as in \cite{krotz_2024}, so we summarize only the step-average form relevant here. Let $\{\Om_q\}_{q=1}^{N_\Omega}$ and $\{\omega_q\}_{q=1}^{N_\Omega}$ be the ordinates and quadrature weights. On the time interval $[t_n,t_{n+1}]$, define
\[
\bar\psi_q(x)=\frac{1}{\dt}\int_{t_n}^{t_{n+1}}\psi_q(x,t)\,dt,
\qquad
\bar\phi(x)=\frac{1}{\dt}\int_{t_n}^{t_{n+1}}\langle\Psi\rangle(x,t)\,dt,
\]
and let $u_q\approx\bar\psi_q$ and $\bar u\approx\bar\phi$, with
\[
\bar u=\frac{1}{4\pi}\sum_{r=1}^{N_\Omega}\omega_r u_r.
\]
After angular discretization, the time-dependent transport equation reads
\begin{align}
\frac{1}{c}\frac{\partial\psi_q}{\partial t}
+\Om_q\cdot\nabla_x\psi_q
+\sigmat\psi_q
=
\sigmas\langle\Psi\rangle+s_q.
\end{align}
Integrating over $[t_n,t_{n+1}]$ and dividing by $\dt$ gives
\begin{align}
\frac{\psi_q^{n+1}-\psi_q^n}{c\dt}
+\Om_q\cdot\nabla_x\bar\psi_q
+\sigmat\bar\psi_q
=
\sigmas\bar\phi+\bar s_q.
\end{align}
Throughout the present work, the deterministic contribution is relabeled at the end of every time step, so the carried deterministic state is reset for the next step. When a nonzero carried term is present, it can be absorbed directly into the source. Approximating the end-of-step value by $\psi_q^{n+1}\approx 2\bar\psi_q \approx \psi_q^{n+1}+\psi_q^n$ yields the step-average equation
\begin{equation}\label{eq:sn_steady}
\Om_q\cdot\nabla_xu_q+\lambda_tu_q=\lambda_s\bar u+\bar s_q,
\qquad
\bar u=\frac{1}{4\pi}\sum_{r=1}^{N_\Omega}\omega_ru_r.
\end{equation}
with
\[
\lambda_t=\sigmat+\frac{2}{c\dt},
\qquad
\lambda_s=\sigmas.
\]
For the equilibrium calculations reported in \cref{sec:numerical}, $c=1$ and $\dt=10^{10}$, so the additional time-averaging contribution is $2\times10^{-10}$ and the solve is numerically indistinguishable from the stationary transport equation at the reported tolerances.

The angular quadrature and spatial basis are also the same as in \cite{krotz_2024}: Gauss--Legendre roots in the polar cosine and equidistant azimuthal angles, together with a third-degree tensor-product Legendre basis in space. The hybrid runs use an $S_8$ discretization, while the tighter Reed reference uses $S_{16}$. In the effectively two-dimensional calculations, symmetry permits restriction to a single hemisphere, reducing the number of ordinates and sweep cost. In the one-dimensional setting, rotational symmetry around the axis removes the azimuthal dependence entirely. Detailed sweep and source-iteration formulas therefore follow \cite{krotz_2024}; the change relevant here is that the deterministic source is generated by the labeled-particle handoff rather than only by an uncollided contribution.

\subsection{QMC implementation}
The role of QMC in the hybrid formulation was discussed in \cref{sec:qmc}. For implementation, the key point is that MC/DC already samples source components, birth locations and times, directions, and event locations from unit-cube coordinates through inverse-CDF or measure-preserving maps. Introducing QMC therefore requires no new transport kernel. In the present implementation, Halton coordinates are used only for the fixed-dimensional source-component, birth-location, birth-time, and initial-direction draws in the transport and relabeling stages; scatter-event sampling is left pseudorandom because the number of collision coordinates required by a history is not known in advance.

The reported calculations use Halton points \cite{halton1960} directly, with no shuffling, scrambling, skipping, or leaping. Within a given time step, the transport solve and its relabeling solve are each initialized from the same unshifted sequence start, so each stage is treated as its own direct Halton replacement rather than as part of one mixed sampling stream across different source measures. Because no randomized QMC is used, the numerical results are summarized through fitted empirical slopes rather than randomized-QMC confidence intervals.

\section{Numerical studies}\label{sec:numerical}
The main quantitative study consists of an equilibrium Reed benchmark and a two-dimensional Dogleg-type benchmark. We then include one illustrative transient Reed calculation and a small proof-of-concept set of non-collision-count switching rules. Each reported equilibrium calculation is performed as one backward-Euler transport step with $\dt=\infty$, represented in MC/DC by $\dt=10^{10}$. After this step, a single scatter-free relabeling solve is applied to exercise the same reconstruction used in transient calculations; it is not required to obtain the reported equilibrium scalar flux. All hybrid clean-up solves use the $S_N$--DG framework described above, source iteration with stopping tolerance $10^{-4}$.

The convergence-rate discussion in this section is intentionally restricted to the fixed-$N_s$ family already computed. Additional labeled-policy runs are included below as single-case proof-of-concept studies rather than as a second global slope study.

\begin{figure}[t]
\centering
\includegraphics[width=0.82\linewidth]{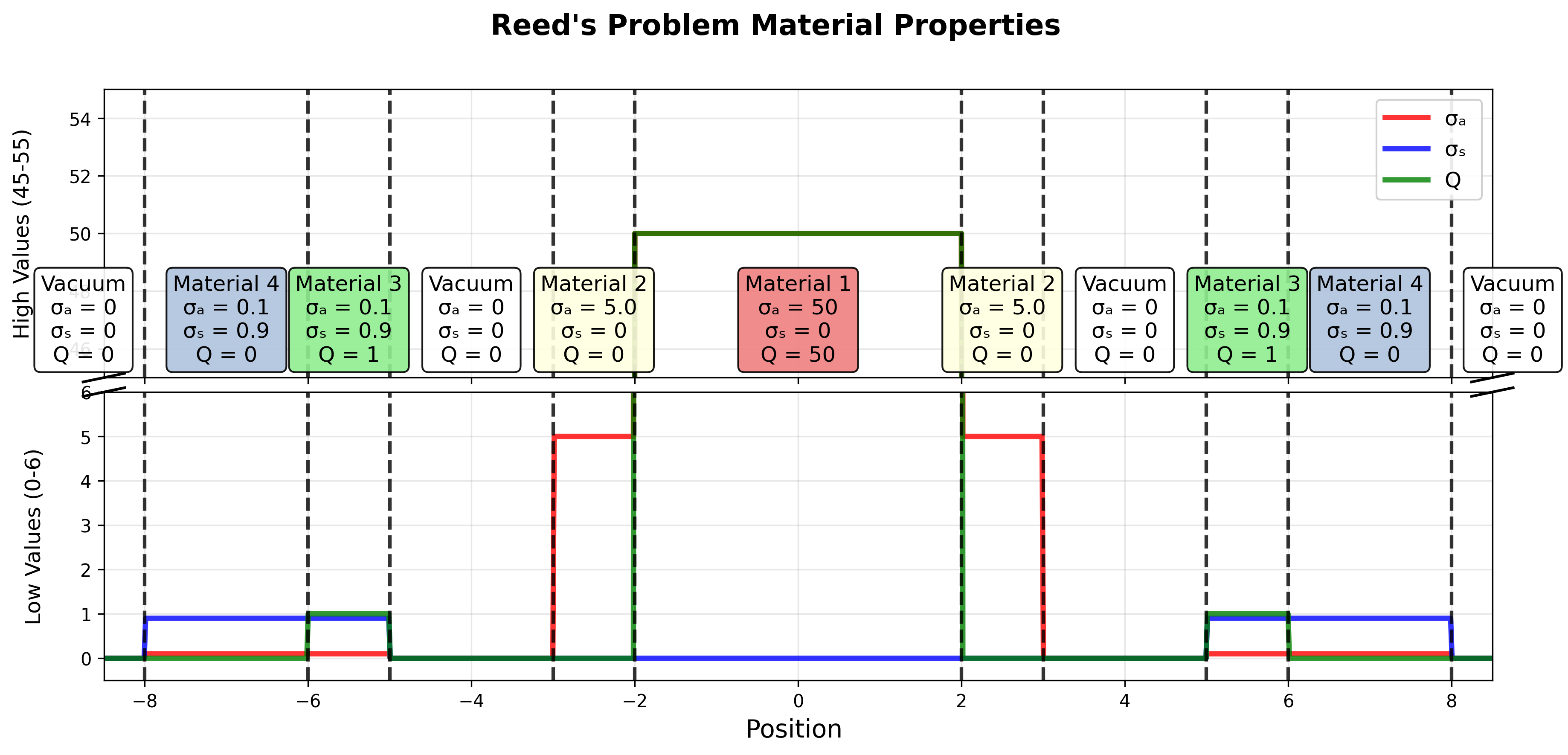}
\caption{Material and source layout for Reed's problem on $x\in[-8,8]$. The duplicated slab uses $(\sigma_a,\sigma_s,Q)=(0.1,0.9,0)$ on $[-8,-6]\cup[6,8]$, $(0.1,0.9,1)$ on $[-6,-5]\cup[5,6]$, vacuum on $[-5,-3]\cup[3,5]$, $(5,0,0)$ on $[-3,-2]\cup[2,3]$, and $(50,0,50)$ on $[-2,2]$.}
\label{fig:reed_geometry}
\end{figure}

\begin{figure}[t]
\centering
\includegraphics[width=0.72\linewidth]{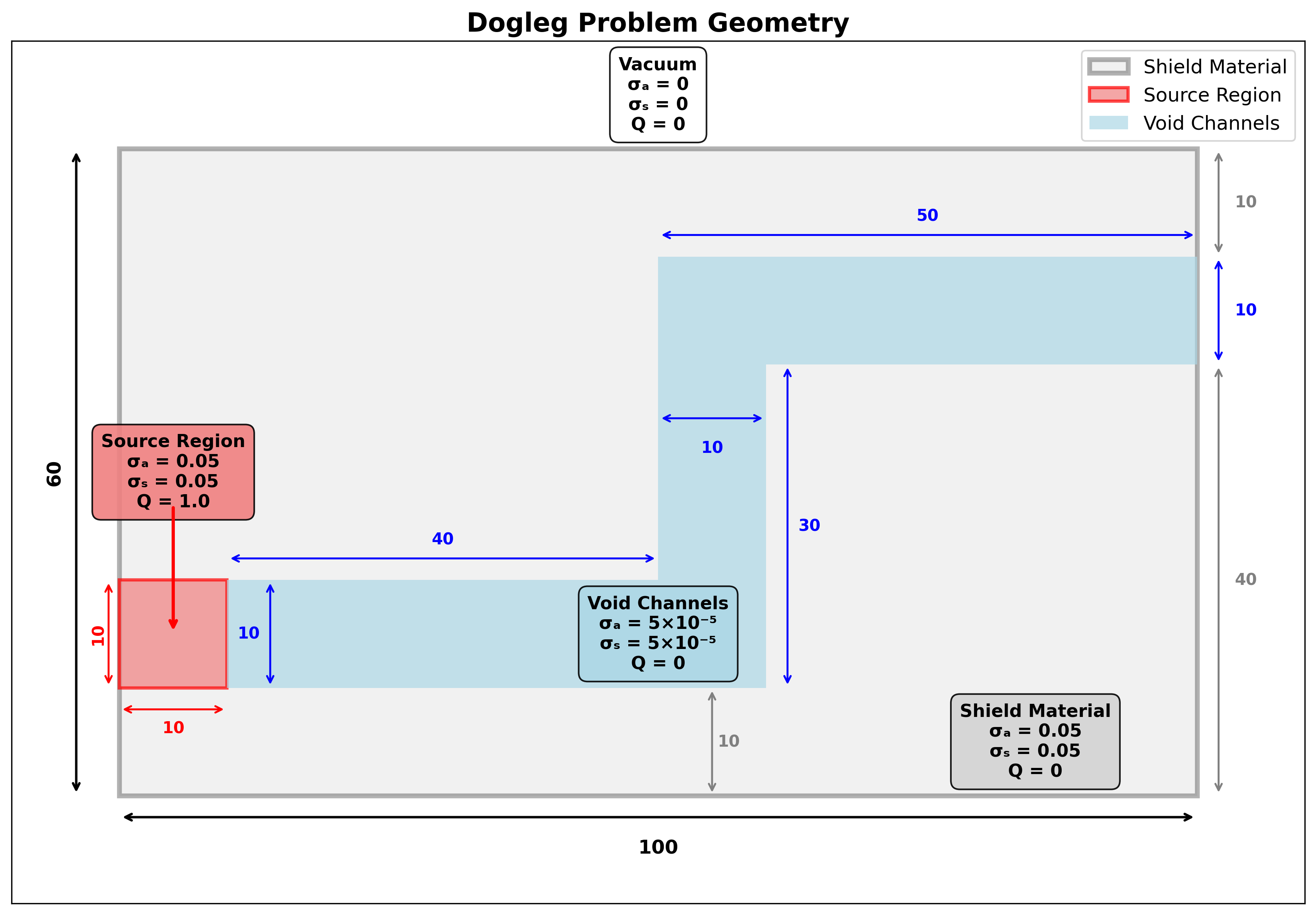}
\caption{Material and source layout for the Dogleg-type benchmark, a two-dimensional reduction of the Kobayashi void-region benchmark. The outer shield uses $(\sigma_a,\sigma_s,Q)=(0.05,0.05,0)$, the source square uses $(0.05,0.05,1)$, and the void channels use $(5\times10^{-5},5\times10^{-5},0)$; the overall domain is $100\times60$ with channel width $10$.}
\label{fig:dogleg_geometry}
\end{figure}

The spatial discretizations are fixed while the particle count and scatter limit vary. Reed's problem is posed on $x\in[-8,8]$ with $64$ uniform cells, vacuum boundaries at $x=\pm 8$, zero initial data, and an $S_8$ angular discretization for the hybrid clean-up. The Dogleg problem uses a $30\times 50$ Cartesian grid together with vacuum boundaries and zero initial data. Material and source parameters for both benchmarks are summarized in \cref{tab:benchmark_setups} and indicated again in \cref{fig:reed_geometry,fig:dogleg_geometry}. The fixed scatter limits are
\begin{equation}\label{eq:scatter_limits}
N_s\in\{0,5,10,20,\infty\},
\end{equation}
where $N_s=\infty$ denotes a non-hybrid MC or QMC calculation with unrestricted scattering and no deterministic clean-up. The error reported in this section is the relative discrete $L^2$ error of the scalar flux with respect to a reference solution. For Reed, the hybrid calculations are compared against a tighter deterministic reference solve on $160$ uniform cells with an $S_{16}$ angular discretization and source-iteration tolerance $10^{-8}$; the reference required $69$ iterations. For Dogleg, the reference is a $10$-million-particle MC calculation. MC runs use fixed seed, while QMC runs use the unshifted Halton replacement described above for birth and direction samples and retain pseudorandom sampling for scatter events.

Reed's problem is a one-dimensional heterogeneous slab benchmark \cite{reed1971new}. The original benchmark uses a symmetry boundary; in the present implementation the symmetry is represented by duplicating the domain. The Dogleg problem is derived from the Kobayashi void-region benchmark \cite{kobayashi2000nea3d}. It uses a two-dimensional duct-like geometry with near-vacuum channels through absorbing and scattering material. The layouts used in the calculations are shown in \cref{fig:reed_geometry,fig:dogleg_geometry}; the proof-of-concept policy study below changes only the Reed center-region scattering coefficient, setting $\sigmas=10$ there.

\begin{table}[t]
\centering
\small
\caption{Benchmark configurations used in the numerical study. All hybrid runs use a third-degree tensor-product Legendre DG basis in space, an $S_8$ angular discretization, source-iteration tolerance $10^{-4}$.}
\begin{tabularx}{\linewidth}{l p{3.2cm} X p{3.2cm}}
\toprule
Problem & Geometry and grid & Material/source parameters & Reference \\
\midrule
Reed & $x\in[-8,8]$, $64$ uniform cells, vacuum inflow at $x=\pm 8$ & $[-8,-6]\cup[6,8]$: $(\sigma_a,\sigma_s,Q)=(0.1,0.9,0)$; $[-6,-5]\cup[5,6]$: $(0.1,0.9,1)$; $[-5,-3]\cup[3,5]$: vacuum; $[-3,-2]\cup[2,3]$: $(5,0,0)$; $[-2,2]$: $(50,0,50)$ & Deterministic $S_{16}$ reference on $160$ uniform cells, tolerance $10^{-8}$, $69$ iterations \\
Dogleg & $[0,100]\times[0,60]$, $30\times 50$ Cartesian cells, vacuum inflow on all boundaries & Shield: $(0.05,0.05,0)$; source square ($10\times10$): $(0.05,0.05,1)$; void channels (width $10$): $(5\times10^{-5},5\times10^{-5},0)$ & $10$-million-particle MC reference \\
\bottomrule
\end{tabularx}
\label{tab:benchmark_setups}
\end{table}

\subsection{Fixed-$N_s$ results}
\begin{figure}[t]
\centering
\includegraphics[width=\linewidth]{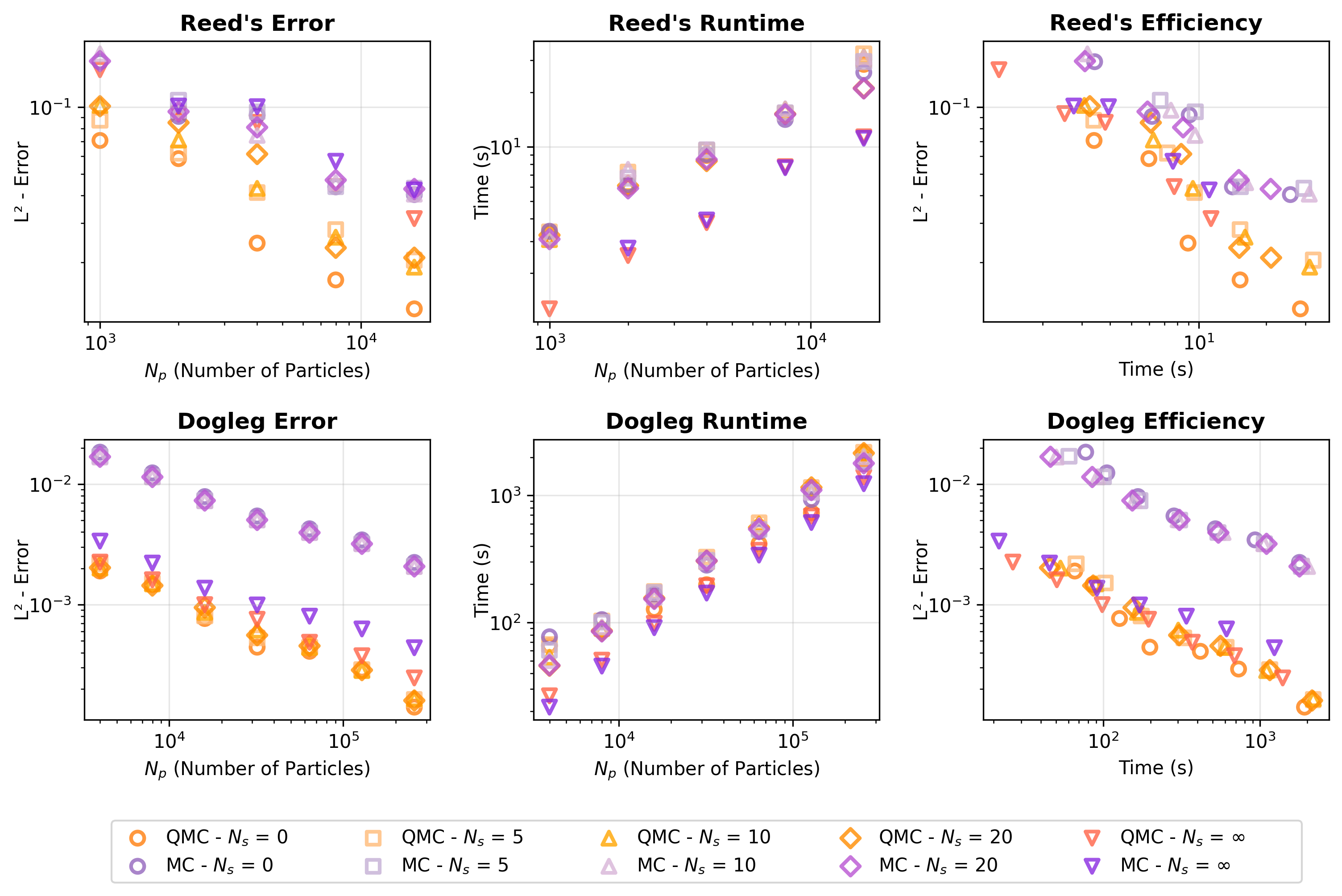}
\caption{Summary of numerical experiments for Reed's problem (top row) and the Dogleg-type problem (bottom row). The columns show relative $L^2$ error versus particle count, runtime versus particle count, and relative $L^2$ error versus runtime. MC and QMC calculations are compared for scatter limits $N_s\in\{0,5,10,20\}$ and for unrestricted non-hybrid calculations with $N_s=\infty$.}
\label{fig:summary}
\end{figure}

\Cref{fig:summary} summarizes the main fixed-$N_s$ calculations. The left column shows relative $L^2$ error as a function of particle count $N_p$. The middle column shows sequential wall time as a function of $N_p$. The right column plots error against runtime, so methods closer to the lower-left are more efficient for a given target accuracy.

For both benchmarks, finite-$N_s$ QMC hybrids are more accurate per particle than the corresponding pseudorandom MC hybrids. The fitted slopes in \cref{tab:rates} show the same trend. In Reed's problem, finite-$N_s$ QMC slopes range from approximately $-0.63$ to $-0.69$, while MC slopes remain close to $-0.5$. In the Dogleg-type problem, finite-$N_s$ QMC slopes are approximately $-0.61$, while MC slopes remain near $-0.49$. The unrestricted non-hybrid QMC calculations improve less, with fitted slopes of approximately $-0.56$ in Reed's problem and $-0.53$ in the Dogleg-type problem.

\begin{table}[t]
\centering
\caption{Average deterministic $S_N$ source iterations and fitted empirical slopes. Slopes are obtained from least-squares fits of $E(N_p)\approx C N_p^{\alpha}$ to the relative discrete $L^2$ error.}
\begin{tabular}{c|ccc|ccc}
\toprule
& \multicolumn{3}{c|}{Reed's problem} & \multicolumn{3}{c}{Dogleg-type problem}\\
\midrule
$N_s$ & $S_N$ iter. & $\alpha_{QMC}$ & $\alpha_{MC}$ & $S_N$ iter. & $\alpha_{QMC}$ & $\alpha_{MC}$\\
\midrule
$0$        & 31 & $-0.69$ & $-0.50$ & 7 & $-0.61$ & $-0.49$\\
$5$        & 26 & $-0.64$ & $-0.51$ & 4 & $-0.61$ & $-0.49$\\
$10$       & 21 & $-0.63$ & $-0.53$ & 1 & $-0.61$ & $-0.49$\\
$20$       & 12 & $-0.64$ & $-0.49$ & 1 & $-0.61$ & $-0.49$\\
$\infty$  & 0  & $-0.56$ & $-0.46$ & 0 & $-0.53$ & $-0.47$\\
\bottomrule
\end{tabular}
\label{tab:rates}
\end{table}

At fixed particle count, unrestricted non-hybrid runs are faster because they do not include a deterministic clean-up solve or relabeling calculation. For QMC, however, the additional accuracy of the hybrid often offsets this overhead in the error-versus-runtime plots. Increasing $N_s$ increases particle work but decreases the deterministic burden. The decrease in $S_N$ source iterations is pronounced: for Reed's problem the average deterministic iteration count falls from $31$ for $N_s=0$ to $12$ for $N_s=20$, and for the Dogleg-type problem it falls from $7$ to $1$. In the present sequential experiments, this indicates that increasing $N_s$ mainly redistributes work between the particle stage and the deterministic clean-up.

\begin{figure}[t]
\centering
\includegraphics[width=\linewidth]{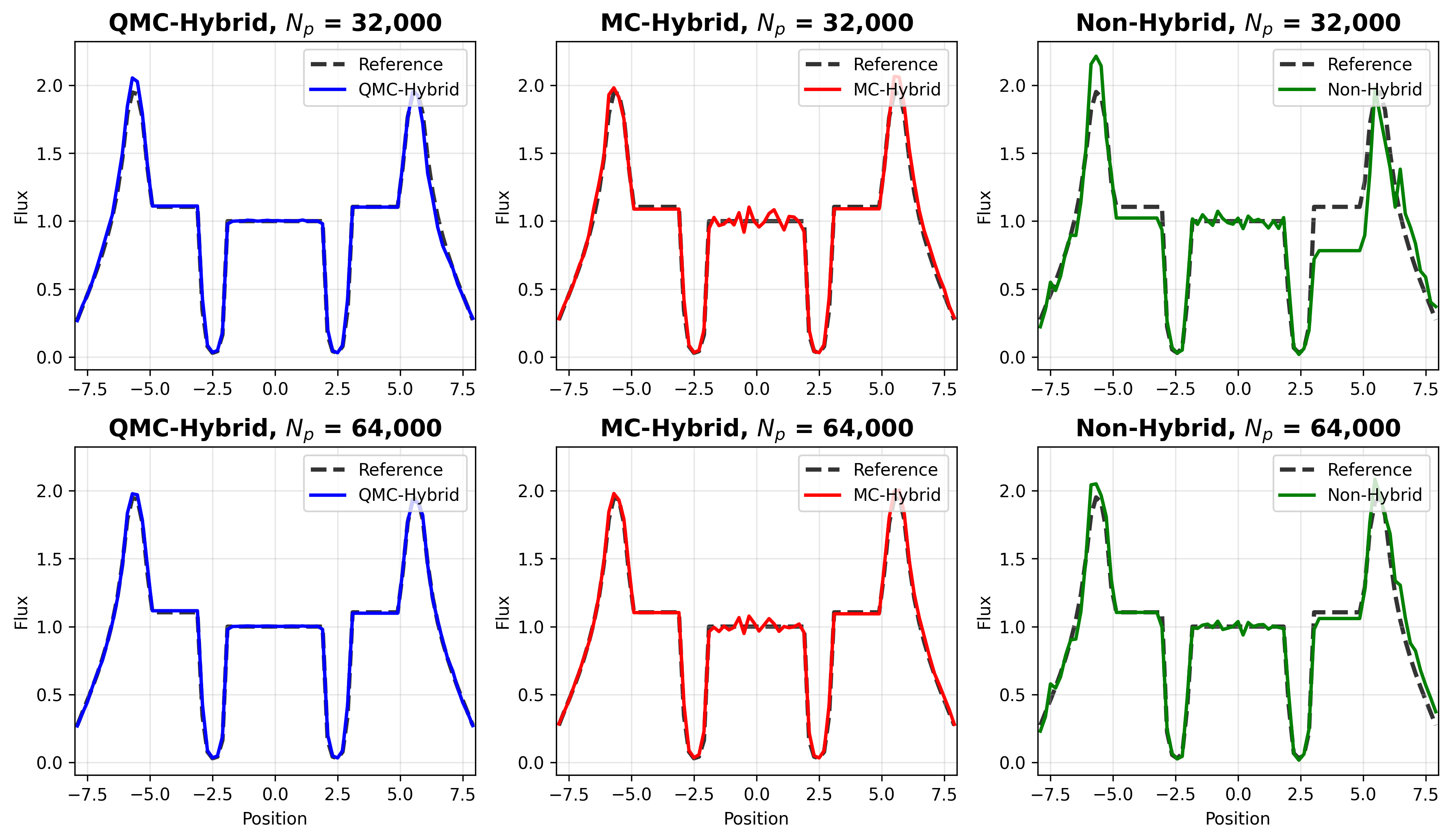}
\caption{Representative scalar-flux outputs for Reed's problem. The panels compare QMC-hybrid, MC-hybrid, and non-hybrid calculations against a reference solution at selected particle counts.}
\label{fig:reeds_outputs}
\end{figure}

\begin{figure}[t]
\centering
\includegraphics[width=0.92\linewidth]{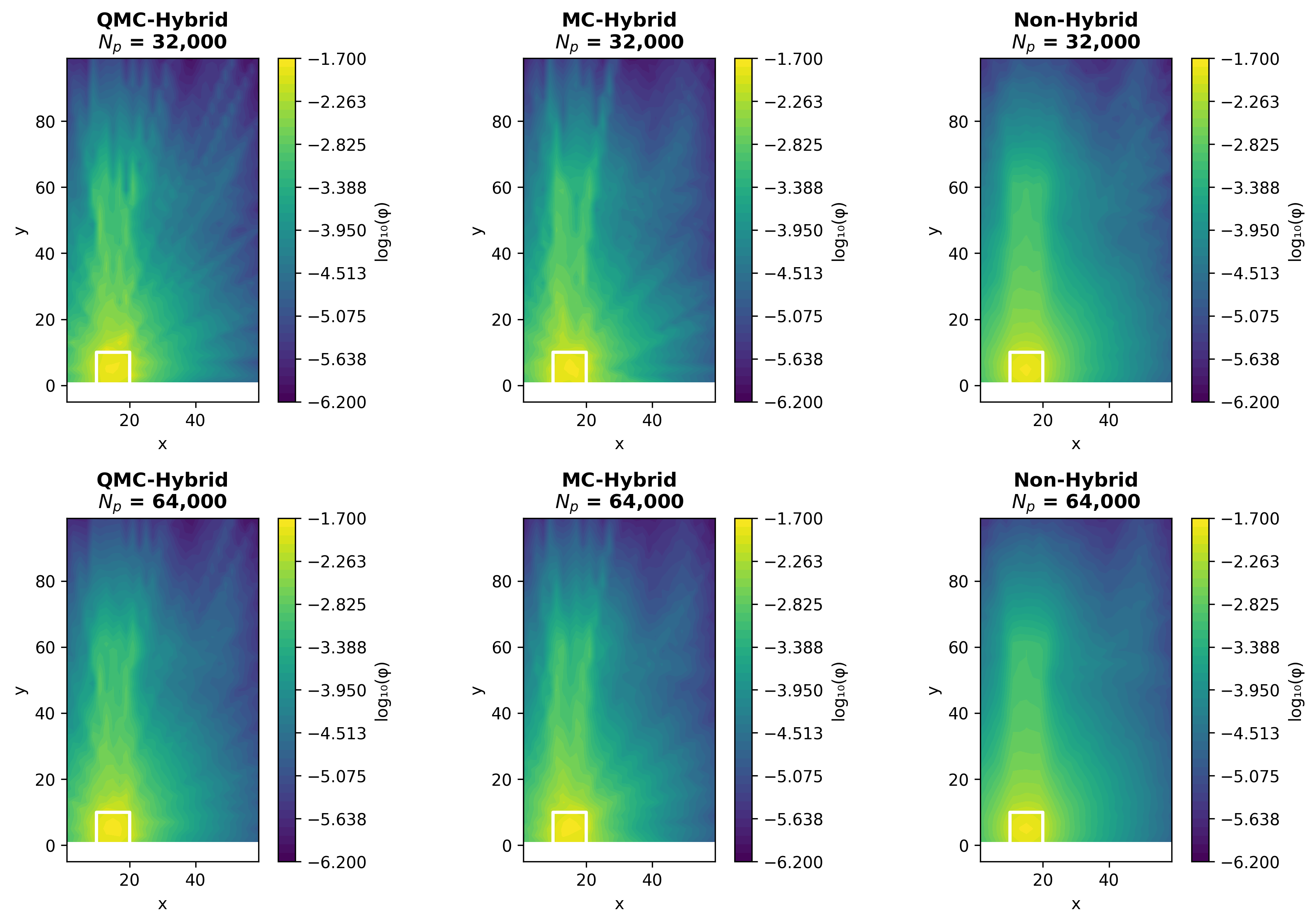}
\caption{Representative scalar-flux outputs for the Dogleg-type benchmark. The panels compare QMC-hybrid, MC-hybrid, and non-hybrid calculations against a reference solution at selected particle counts.}
\label{fig:dogleg_outputs}
\end{figure}

Representative scalar-flux outputs are shown in \cref{fig:reeds_outputs,fig:dogleg_outputs}. These plots are not the main quantitative comparison, but they indicate how the aggregate errors arise. The QMC hybrid outputs show reduced sampling noise relative to MC at comparable particle counts, especially in regions where the scalar flux is small or spatially localized.

\subsection{Transient Reed illustration}
\begin{figure}[t]
\centering
\includegraphics[width=\linewidth]{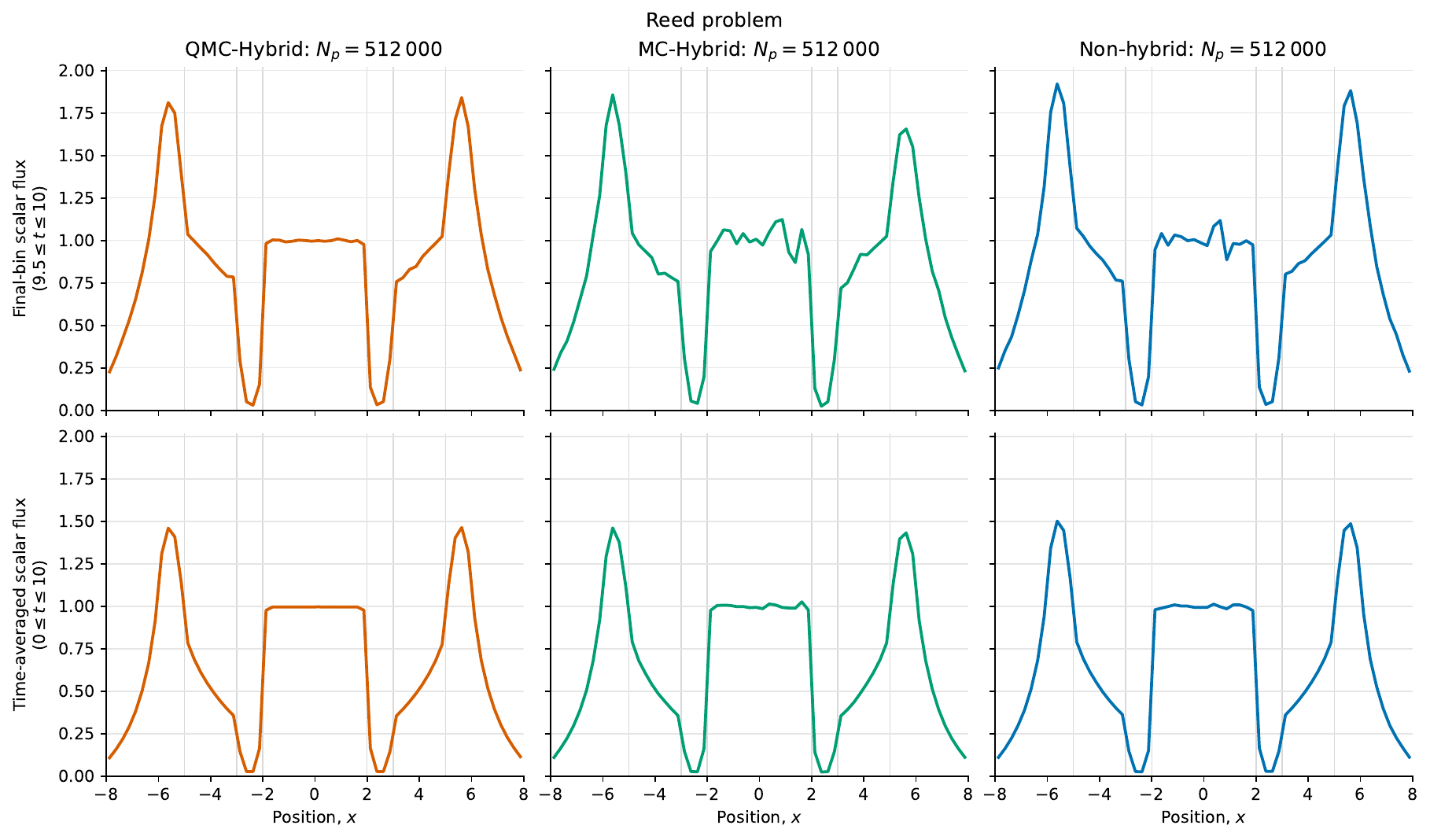}
\caption{Illustrative transient Reed calculation on $t\in[0,10]$ with $20$ uniform time steps and $N_p=512{,}000$ particles per step. Left to right: QMC-hybrid, MC-hybrid, and non-hybrid runs. The top row shows scalar flux averaged over the final step $[9.5,10]$, and the bottom row shows scalar flux averaged over the full interval $[0,10]$.}
\label{fig:reeds_transient_outputs}
\end{figure}

To verify that the same machinery carries over to repeated time stepping, we also ran a transient Reed calculation on $t\in[0,10]$ using $20$ uniform time steps and $N_p=512{,}000$ total particles. The geometry and material data are the same as in the steady Reed benchmark, and the same replacement-based scatter-free relabeling described in \cref{sec:implementation_qmc} is applied after each step. \Cref{fig:reeds_transient_outputs} compares a QMC-hybrid run, a pseudorandom MC-hybrid run, and a non-hybrid run. The top row shows the scalar flux averaged over the final time step $[9.5,10]$, while the bottom row shows the scalar flux averaged over the full interval $[0,10]$.

This example is intended as a qualitative transient check rather than as a second error-convergence study. Even so, the same pattern seen in the equilibrium runs remains visible: the QMC-hybrid solution is smoother than the MC-hybrid and non-hybrid solutions, especially across the central plateau and near the sharp transitions between material regions. The figure therefore indicates that the fixed-dimensional low-discrepancy source sampling and repeated replacement-based relabeling remain effective when the hybrid is advanced through multiple time steps.

\subsection{Proof-of-concept labeled-policy runs}
To illustrate policy flexibility beyond collision count, we performed additional single-case runs on a modified Reed problem in which the center region was made strongly scattering by setting $\sigmas=10$ there. The purpose is to show that qualitatively different switching rules can be inserted into the same source-accounting framework without visibly degrading solution quality, and to indicate how they shift the deterministic workload.

All four policy runs used $32{,}000$ particles. The reference for these comparisons is a high-accuracy $S_{16}$ solution on $160$ spatial cells with source-iteration stopping tolerance $10^{-8}$, which required $64$ iterations. The baseline is the uncollided/collided hybrid, that is, the fixed-$N_s$ policy with $N_s=0$. Three alternative policies were tested. In the direction-triggered policy, a particle is transferred to $\Hlabel$ as soon as it becomes left-moving in the duplicated-domain Reed geometry, so this rule has no particular physical motivation here and should be read only as an illustrative geometric switching test. In the weight-triggered policy, the transfer occurs during an event once the current particle weight drops below $10\%$ of its birth weight; this is used here as a computational handoff heuristic rather than as a proxy for collision order. In the material-triggered policy, the global scatter limit is $N_s=50$, but upon entering the center region a material-local counter is reset and only one additional explicit scatter is allowed there before handoff, that is, $N_s^{(m)}=1$ in that material.

\begin{table}[t]
\centering
\caption{Proof-of-concept labeled-policy runs on a modified Reed problem with $\sigmas=10$ in the center region. Reported are the relative $L^2$ scalar-flux error, the average number of deterministic source iterations, and the sequential wall time. These runs were not tuned as performance studies; the timings are included only as proof-of-concept cost indicators for further exploration.}
\begin{tabular}{lccc}
\toprule
Policy & Relative $L^2$ error & $S_N$ iter. & Wall time [s]\\
\midrule
Fixed $N_s=0$ & $10.34\%$ & $32$ & $2.68$\\
Direction-triggered & $10.40\%$ & $32$ & $2.73$\\
Weight-triggered & $11.76\%$ & $9$ & $1.57$\\
Material-triggered & $9.81\%$ & $5$ & $1.44$\\
\bottomrule
\end{tabular}
\label{tab:labeled_policies}
\end{table}

\Cref{tab:labeled_policies} shows three things. First, all three policies remain in the same roughly $10\%$--$12\%$ relative-error range as the baseline uncollided/collided hybrid, so the modified switching rules do not qualitatively change the solution accuracy in this example. Second, the direction-triggered rule is deliberately ad hoc: it confirms that the handoff need not be tied to collision count, but it has no physical motivation here and in this test leaves both the deterministic iteration count and the runtime essentially unchanged. Third, the material- and weight-triggered rules reduce the number of deterministic source iterations from $32$ to $5$ and $9$, respectively, and in these unoptimized sequential runs also reduce the wall time from $2.68$ s to $1.44$ s and $1.57$ s. The weight-triggered rule is especially interesting because it acts as a conservative alternative to Russian roulette: instead of terminating low-weight particles, their remaining contribution is transferred into the deterministic source. This suggests natural interaction with weight windows. We therefore present these runs as proof-of-concept demonstrations of a broader policy design space rather than as optimized performance results.

\section{Discussion and conclusions}\label{sec:discussion_conclusion}
The labeled-particle formulation identifies the central structural ingredient of the hybrid. The handoff rule need not be tied to a fixed collision count, but the accounting of scattering must remain exact. In explicit MC mode, scattering is sampled directly and particle weight is reduced only by absorption. In hybridized mode, scattering is not sampled; instead, the particle attenuates with the total cross section and the removed scattering contribution is passed to the deterministic solver. Once this balance is enforced, the switching rule becomes a design choice rather than a modeling constraint.

The numerical study supports four main observations. First, on the Reed and Dogleg benchmarks considered here, finite-$N_s$ hybrids make the implemented Halton source sampling more effective than unrestricted particle transport, as reflected in the steeper empirical QMC error slopes. A plausible interpretation is that each low-discrepancy source sample is accompanied by only a bounded amount of additional pseudorandom collision sampling before the particle enters the scatter-free $\Hlabel$ state, whereas unrestricted transport superimposes a much more variable sequence of pseudorandom collision draws on the same fixed-dimensional Halton sample. Second, $N_s$ acts as a genuine work-sharing lever. Across these examples, changing $N_s$ shifts work between the particle stage and the deterministic clean-up while keeping the overall accuracy level competitive. That flexibility can be substantial when the Monte Carlo stage is fast or highly parallel, because it offers a direct way to push work toward the solver that is cheaper on the available hardware without changing the underlying transport model. Third, the transient Reed illustration suggests that the same qualitative smoothing carries through repeated relabeling steps: the QMC-hybrid solution remains visibly smoother than its pseudorandom counterparts even when the hybrid is advanced over many time steps. Lastly, the modified-Reed policy runs confirm that the same source-accounting framework accommodates qualitatively different switching rules. This points to a broad design space from physics-motivated approaches like the presented material-triggered policy to rather arbitrary policies like 
the direction-triggered rule. The weight-triggered rule in particular can be interpreted as a conservative deterministic replacement for Russian roulette and may pair naturally with weight windows.

The present scope is intentionally focused. The main quantitative error study is restricted to the equilibrium Reed and Dogleg benchmarks so that the effects of $N_s$ and the switching rules can be examined without a larger transient parameter study. The transient and non-collision-count examples are included as targeted illustrations rather than exhaustive policy maps. Scattering is isotropic, and QMC is implemented with unshifted Halton sampling on the fixed-dimensional source variables rather than with randomized QMC and uncertainty bands. These restrictions keep the current study compact while still exposing the main structural opportunities of the method.

Future work includes randomized QMC uncertainty quantification, broader transient benchmarks, adaptive switching policies, angular-order sensitivity studies for finite $N_s$, and parallel implementations. More broadly, the labeled formulation exposes a remarkably broad design space rather than a single preferred hybrid. Streaming regions, ducts, and detector lines of sight can remain in explicit MC mode; optically thick scattering regions can be hybridized; low-weight particles can be converted into deterministic source contributions rather than being removed by roulette; and hardware-aware policies can shift work between the particle and deterministic stages to match the strengths of a given implementation.

\section*{Acknowledgements}
This work was supported by the Center for Exascale Monte-Carlo Neutron Transport (CEMeNT), a PSAAP-III project funded by the Department of Energy under Grant DE-NA003967 and by the Center for Advancement of the Radiation Resilience of Electronics(CARRE) under the Department of Energy (DoE) National Nuclear Safetey Administration (NNSA) award number DE--NA0004268.

The authors acknowledge the use of AI tools in the preparation of this manuscript. ChatGPT 5.4 was used to assist with writing and editing, and Copilot/Claude Sonnet was used to assist with coding-related tasks, including automation for repeated runs and plotting. All content, analysis, figures, and conclusions were reviewed and verified by the authors, who take full responsibility for the accuracy and integrity of the manuscript.

\section*{Data and code availability}
The manuscript source, input files, and processed data used to generate the reported figures and tables are available from the corresponding author on reasonable request. A development version of the MC/DC implementation used for this study is available at \url{https://github.com/johannonymous123/labeled-particle-hybrid-mc-dg.git}.

\bibliographystyle{ans_js}
\bibliography{main}

\end{document}